\documentclass[11pt]{article}

\usepackage[utf8]{inputenc}
\usepackage[T1]{fontenc}
\usepackage{amsmath,amssymb}
\usepackage{graphicx}
\usepackage{booktabs}
\usepackage{hyperref}
\usepackage{natbib}
\usepackage{algorithm}
\usepackage{algpseudocode}
\usepackage{geometry}
\usepackage{placeins}
\title{Fast generation and analysis of random binary matrices with fixed marginals via bitpacking and GPU acceleration}

\author{Giovanni Strona\textsuperscript{1,*} \and Giulio Virginio Clemente\textsuperscript{1}\\[6pt]
\textsuperscript{1}European Commission, Joint Research Centre (JRC), Ispra, Italy\\
\textsuperscript{*}Corresponding author: giovanni.strona@ec.europa.eu}

\date{}

\begin{document}

\maketitle

\begin{abstract}
Generating random binary matrices with prescribed marginal totals is a fundamental task in pattern detection across multiple fields, including ecology, genomics, social sciences, psychology, and economics. Methods dedicated to this goal must sample random matrices uniformly from the universe of matrices with the target marginals, and must do so efficiently, since thousands of matrices are needed to achieve adequate statistical power. Available solutions rely on Markov Chain approaches that apply progressive small changes to an initial matrix, exchanging zeros and ones following simple rules that preserve marginal totals. While these rules introduce no bias, ensuring proper mixing, and hence uniform sampling, requires many elementary changes, constituting a basic optimization bottleneck. State-of-the-art approaches using trades to randomize many cells per step have provided massive speedups over classical checkerboard-swapping algorithms. However, recent incremental gains suggest limited remaining room for optimization. Here we challenge this perception by introducing ``Fireball'', an unbiased algorithm with three innovations: a bitpacked redesign of the Curveball algorithm, representing matrix rows as 64-bit integers to enable hardware-accelerated bitwise operations that reduce sequential operations by tens of times; massive GPU parallelization of trades and matrix processing, which combined with bitpacking yields raw speedups of 3 orders of magnitude ($1{,}012\times$--$8{,}665\times$, median speedup $2{,}867\times$) over the fastest available tool; and the extension of these advances to metric computation itself, demonstrated with a bitpacked, GPU-parallelized implementation of the nestedness metric NODF. Combined, Fireball and this NODF implementation achieve speedups of four-five orders of magnitude ($6{,}269\times$--$224{,}290\times$, median speedup $79{,}733\times$), turning analyses that once took days into ones completed in seconds.
\end{abstract}


\newpage

Many real-world systems can be represented as bipartite networks/binary matrices, and investigating their structure offers fundamental insights into how these systems work~\cite{Neal_etal2024}. However, metrics used to quantify matrix structure---such as nestedness and the C-score---are strongly influenced by basic matrix properties like size, fill, and marginal totals, so they cannot be used on their own to infer generative processes from observed patterns. Instead, they must be compared against the same metric computed on a large number of randomized (``null'') matrices that preserve these basic properties while being independent of the pattern-generative process the metric aims to capture~\cite{Gotelli_Ulrich2012, Neal_etal2024, Strona_etal2018, Ulrich_Gotelli2013}. Among the choices over which properties to retain, preserving marginal totals is the soundest approach~\cite{Gotelli_Entsminger2001, Gotelli_Ulrich2012, Miklos_Podani2004, Strona_Fattorini2014, Ulrich_Gotelli2007}, both from a statistical perspective, as it limits false detection of patterns (type~I errors), and from a conceptual one, as marginal totals often reflect fundamental real-world processes that must be accounted for to ensure a sound quantification and interpretation of matrix structural patterns. For instance, in a species-by-locality matrix, row totals reflect dispersal ability and niche breadth while column totals reflect island area and habitat diversity.

Generating random matrices with prescribed marginal totals---equivalent to generating random bipartite networks with a prescribed degree distribution---has received much attention~\cite{Carstens_etal2018, Berger_Carstens2018, Gotelli_Entsminger2001, JacobienCarstens_etal2018, Miklos_Podani2004, Neal_etal2024, Rao_etal1996, Saracco_etal2015, Verhelst2008}. The essential challenge is that satisfying the marginal constraint should not bias sampling toward matrices with particular structure: the procedure should achieve uniform sampling of the space of possible configurations, since deviations from uniformity may invalidate significance and effect-size assessments.

Algorithms that fill matrices from scratch either fail to ensure exact uniform sampling~\cite{Chen_etal2005, Chen_Small2005, Gotelli_Entsminger2001} or are computationally impractical for real-world settings~\cite{Miller_Harrison2013}. By contrast, various Markov Chain (MC) approaches based on progressive, localized randomizations, are proven to converge toward uniform sampling~\cite{Carstens2015, Miklos_Podani2004} while also benefiting from efficient algorithms~\cite{ContrerasCatalan_Riondato2026, Godard_Neal2022, Strona_etal2014}, being therefore the most common choice for fast randomization of large matrices.

For decades, the standard approach was swapping diagonals in $2\times2$ checkerboard units---$2\times2$ submatrices identified between random row/column pairs---leaving marginal totals unchanged~\cite{Connor_Simberloff1979, Miklos_Podani2004}. This is highly inefficient: eligible units require many random attempts to find, and each swap changes only four cells, so convergence typically needs tens of thousands of swaps even for moderate matrices. A major breakthrough replaced checkerboard swaps with ``trades'' between row (or column) pairs: rather than searching for a specific $2\times2$ pattern, a trade identifies all elements exclusive to each row and redistributes them, effectively performing all possible checkerboard swaps between that pair at once~\cite{Strona_etal2014, Verhelst2008}. The ``Curveball'' algorithm~\cite{Strona_etal2014} became the standard for null matrix generation, with uniform-sampling proved~\cite{Carstens2015} and extensions to all network types~\cite{Carstens_etal2018}. More recently, a derivative algorithm, Fastball~\cite{Godard_Neal2022} further improved runtime by removing Curveball's costly sorting steps, without sacrificing its statistical properties.

But how fast is fast enough? The exact mixing time of MC algorithms is not known and cannot be computed analytically~\cite{Berger_Carstens2018, JacobienCarstens_etal2018}, though an upper-bound formula has recently been proposed~\cite{Fu_etal2026}, so the only safeguard is a conservatively large, size-scaling number of steps~\cite{Fayle_Manica2010, Gotelli_Ulrich2011, Lehsten_Harmand2006, Miklos_Podani2004}---costly given that most applications require 1,000--10,000 null matrices. Even with current methods, generation time is non-negligible: Godard and Neal~\cite{Godard_Neal2022} reported 11 minutes to generate 164,710 matrices of size $102 \times 5086$ using optimized Fastball (vs.\ 27 minutes for C++ Curveball) on an Apple M1 Max.

What makes the question (``how fast is fast enough'') extremely relevant today is that, in general, advances in data availability are consistently outpacing gains in computational efficiency, with the faster algorithms being continuously offset by the need to process larger inputs. Even the ecological field, which has typically relied on matrices of moderate size, is consistently moving in the direction of big data~\cite{Farley_etal2018, Hampton_etal2013}, thanks to the rapid advances in monitoring and data collection techniques~\cite{Buchner_etal2025, Ji_etal2013}, as well as to the constant growth in the recognition of---and inflow of data from---large scale, AI powered citizen science initiatives~\cite{Dickinson_etal2010, Johnston_etal2023, Kobori_etal2016}. The same applies to genetic data.

Here we advance the field of fixed-margin matrix randomization by introducing three deeply intertwined innovations that, together, provide a speedup of several orders of magnitude relative to the current state of the art: a bitpacked matrix representation; the exploitation of modern GPU architecture; and the extension of these two approaches to the computation of standard matrix structural metrics. In the following sections we describe in detail our algorithmic innovations and implementation, and present benchmarks against the fastest currently available tool.

\section*{Results}

We developed a novel randomization pipeline that builds on the trade-based approach of Curveball and Fastball, while introducing two complementary, major optimizations at the interface between algorithmic and hardware levels. The first one is a bitpacked matrix representation. Each row in a binary matrix is a sequence of zeros and ones. If these sequences are stored as arrays of numbers, where each zero or one constitutes an individual element, any operation---for instance, comparing two rows of length $n$---requires the processor to perform $n$ element-wise comparisons, one per array entry. However, a sequence of zeros and ones can also be interpreted as the binary representation of a number, where each element corresponds to a single bit. For instance, a sequence of 64 zeros and ones encodes a 64-bit unsigned integer (\texttt{uint64}). A 64-bit CPU is designed to read and operate on 64 bits simultaneously, meaning that a bitwise comparison of two \texttt{uint64} values takes a single CPU clock cycle---the same cost as comparing one individual element in a standard array representation. Consequently, by first ``packing'' matrix rows into 64-element blocks (words) and then performing all randomization operations word by word rather than element by element, the number of operations reduces from $n$ to $\lceil n/64 \rceil$, yielding a theoretical improvement in computational throughput of $64\times$ per single operation on a matrix pair. We redesigned the Curveball steps (pairwise row comparison, random reallocation of tradeable elements) so that the bitpacked representation could be maintained throughout. Note that we refer here to 64-bit bitpacking as this is what we used for our GPU implementation (which was preferable than a 32-bit bitpacking consistent with GPU native 32-bit architecture, see Methods for details). But, as we demonstrate below, the approach can be scaled up in CPU on modern hardware, as even consumer-grade machines offer tools that permit larger, fully parallelized bitpacking (256--512 bits) on 64-bit CPU architecture.

The second optimization consists in parallelization of both trades within a matrix and across multiple matrices. A key property of the approaches based on curveball trades is that rows can be partitioned into non-overlapping pairs, with all pairs traded simultaneously within a single round---a scheme known as a ``global curveball trade''~\cite{Berger_Carstens2018, JacobienCarstens_etal2018, Carstens_etal2016}. Because each row appears in exactly one pair per round, trades within the same round are fully independent: they read and modify disjoint portions of the matrix, requiring no synchronization or conflict resolution. This independence maps naturally onto parallel hardware, where each GPU thread (or CPU core) handles one pair, executing all trades in a round concurrently. This means that if we assign to each GPU thread the task of performing a single trade, there will be no conflicts between the operations performed by concurrent threads within the same round. In practice, a random pairing is generated at the start of each round, and threads execute all trades in parallel before proceeding to the next round---the final output being statistically equivalent to that produced by sequential execution on a single CPU. This principle applies to CPU parallelization as well, but with an important difference: a modern GPU provides tens of thousands of threads available simultaneously, whereas the same machine would typically provide access to only a handful of CPU cores---making the GPU advantage substantial. Furthermore, depending on the size of the matrix to be randomized, GPU threads can operate simultaneously not only on many trades within a single matrix, but also across multiple matrices at once, with each matrix assigned to an independent group of threads. Full utilisation is achieved when all threads are kept busy at all times, making the approach particularly powerful for the generation of many large null matrices---which is precisely where existing implementations currently struggle most.

\begin{figure*}[t!]
\centering
\includegraphics[width=0.9\textwidth]{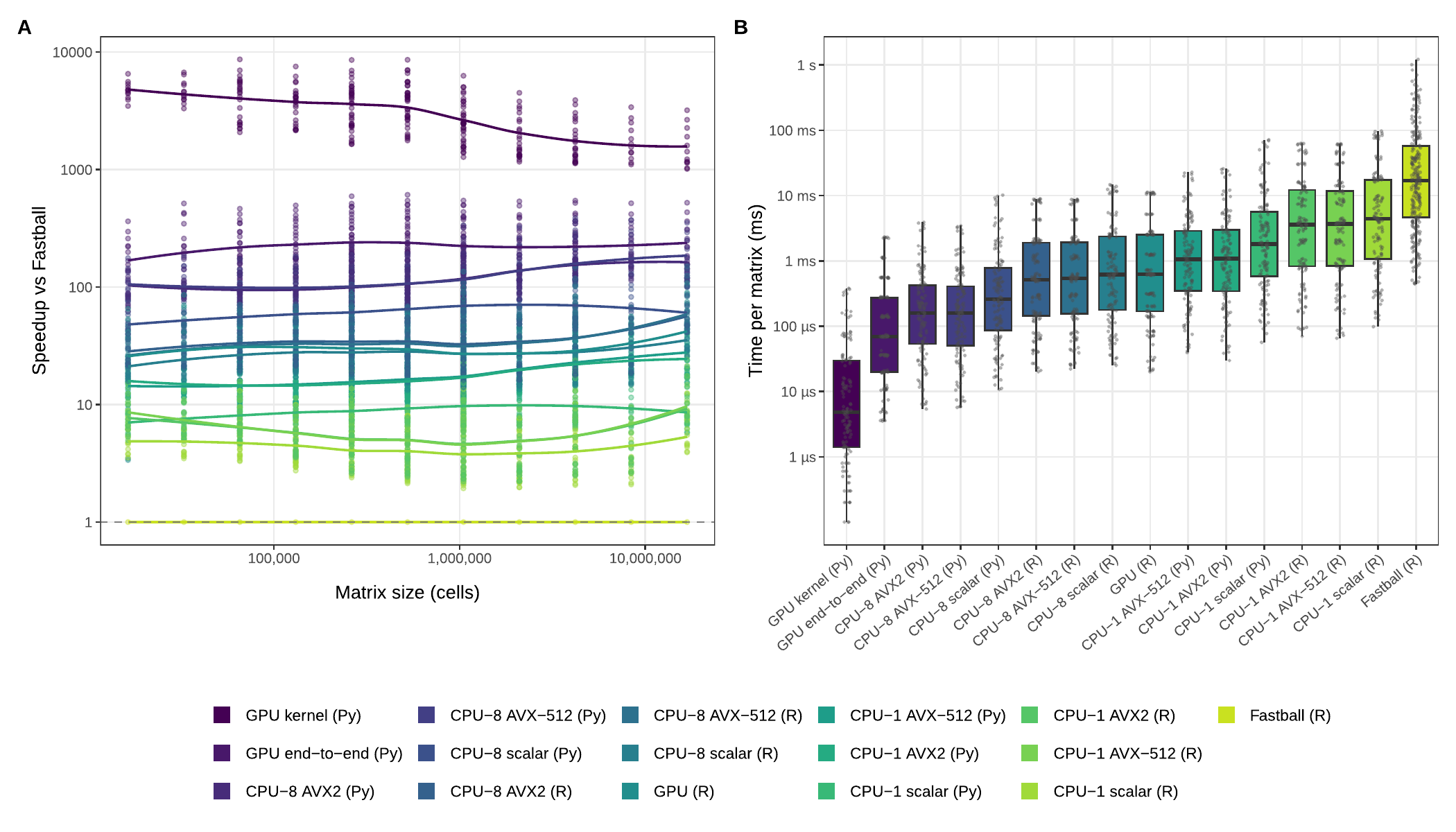}
\caption{Performance benchmarks of Fireball vs.\ Fastball across 126 matrix configurations varying in size, shape and fill. The figure shows raw GPU speedup, end-to-end speedup including GPU$\to$CPU data transfer in Python and R, and CPU-only bitpacked implementations (scalar, AVX2, AVX-512; single- and multi-threaded) compared to Fastball. The comparison refers to Fireball and Fastball performing the same number of trades. In Supplementary Figure S2 we report the comparison for comparable Markov Chain mixing, achieved by setting the number of trades for Fastball to $1.38\times$ that of Fireball (see Methods for details).}
\label{fig:benchmarks}
\end{figure*}

The resulting procedure---which we name ``Fireball''---provides a massive speedup compared to available methods (Fig.~\ref{fig:benchmarks}). If we focus on raw matrix generation speed in GPU, the speedup surpasses 3 orders of magnitude (ranging from $1{,}012\times$ to $8{,}665\times$, median $2{,}867\times$ across 126 matrices with varying size, shape and fill; see Methods for details, and Table~1). At that point, the data are ready to be used in other GPU pipelines. However, if the data need to be transferred back to CPU, then the overhead costs of data conversion and transfer dominate computing time. Still, the speedup remains massive, with a median of $213\times$ in Python and $29\times$ (with respect to Fireball) in R, with the large difference emerging from the different ways the two programming languages handle data types. Specifically, Python can store values in binary matrices (numpy arrays) as 8-bit unsigned integers (costing one byte per matrix element). By contrast, in R, the smallest numeric type supporting matrix operations is 32-bit integer (costing four bytes per element). These results clearly identify an advantage in not transferring matrices back to CPU, and to develop, instead, GPU implementations of the metrics for which the null matrices are being generated.

Most classical (and still highly relevant) matrix structural measures motivating the generation of null matrices, such as nestedness~\cite{Ulrich_etal2009} and co-occurrence~\cite{Gotelli2000} metrics, are characterized by computational procedures mechanically similar to the Curveball randomization approach, where pairs of matrix rows (or columns) are compared to identify shared and exclusive elements, which is identical to the first step of a curveball trade. Consequently, at least for this class of matrix structural metrics, the same optimizations that we applied to the randomization procedure can be equally applied to the computation of ecological metrics (on both the original and the randomized matrices) directly on the GPU. This yields two independent benefits: first, null matrices never need to leave the GPU, eliminating transfer overhead entirely; second, metric computation itself is dramatically accelerated, with potential massive gains relative to current workflows.

As a proof of concept, we developed a GPU-accelerated bitpacked version of the popular nestedness metric NODF (Nestedness based on Overlap and Decreasing Fill~\cite{AlmeidaNeto_etal2008}), following the same logic applied to Fireball. Actually, the analytical nature of the metric makes the bitpacked implementation and GPU parallelization very straightforward, and considerably less challenging than that of Fireball (see Methods for details). The implementation was extensively tested (on all bipartite networks from Web of Life database~\cite{Fortuna_etal2014}, see methods) and produced raw NODF values identical to those obtained with \emph{vegan::nestednodf}, together with highly concordant Z-scores from the corresponding null model analyses (see Methods and Supplementary Fig.~S1 for quantitative comparisons).

\begin{figure*}[t!]
\centering
\includegraphics[width=0.9\textwidth]{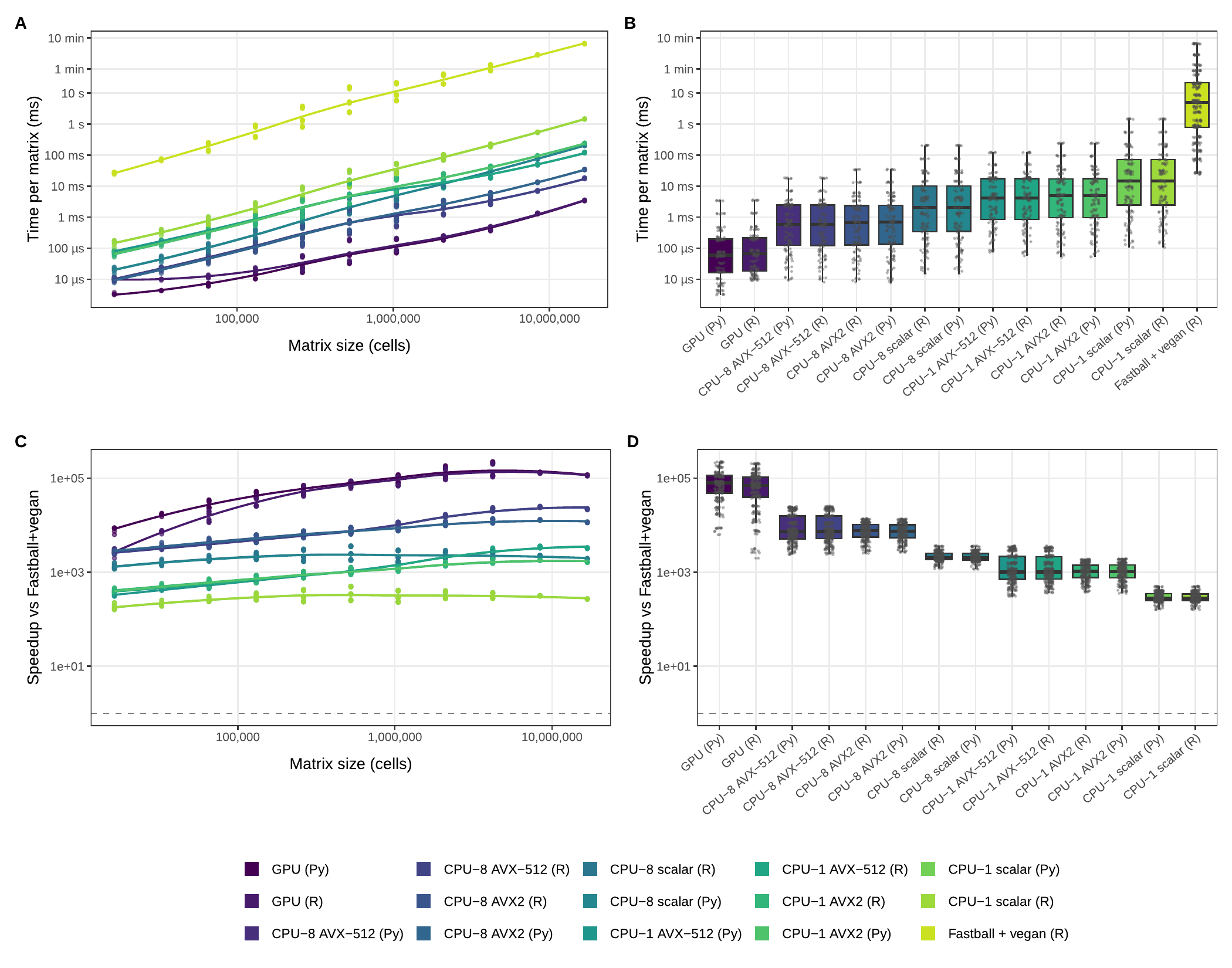}
\caption{Combined Fireball + GPU NODF benchmarks. Speedup of Fireball GPU NODF vs.\ Fastball + vegan::nestednodf as a function of matrix size. CPU bitpacked NODF speedups under different parallelization and SIMD configurations. GPU implementations achieve speedups of up to 5 orders of magnitude (${\sim}250{,}000\times$), driven primarily by GPU-side NODF computation with no data transfer overhead. The comparison refers to Fireball and Fastball performing the same number of trades. In Supplementary Figure S3 we report the comparison for comparable Markov Chain mixing, achieved by setting the number of trades for Fastball to $1.38\times$ that of Fireball (see Methods for details).}
\label{fig:nodf}
\end{figure*}

We tested the new implementation on the same set of matrices used to benchmark Fireball. The combined, beneficial impact of bitpacking and GPU parallization is huge, with a maximum, measured speedup of $224{,}290\times$ compared to Fastball+vegan::nestednodf, and a median speedup of $79{,}733\times$. Days of computation with standard tools become a split second with our GPU pipeline. More notably, the bitpacking advantage alone in the CPU Fireball implementations provides a median speedup of ${\sim}283\times$ in both the R and Python implementation under minimal resources (1 core, 64-bit bitpacking), which can grow by factors of tens if more resources are allocated (up to $>7{,}000\times$ median speedup under 8-core parallelization and bitpacking at 256--512 bits). This offers an instant, solid alternative to extant tools which does not even require GPU access (Fig.~\ref{fig:nodf}, Table~\ref{tab:speedup}).

\begin{figure*}[t!]
\centering
\includegraphics[width=0.9\textwidth]{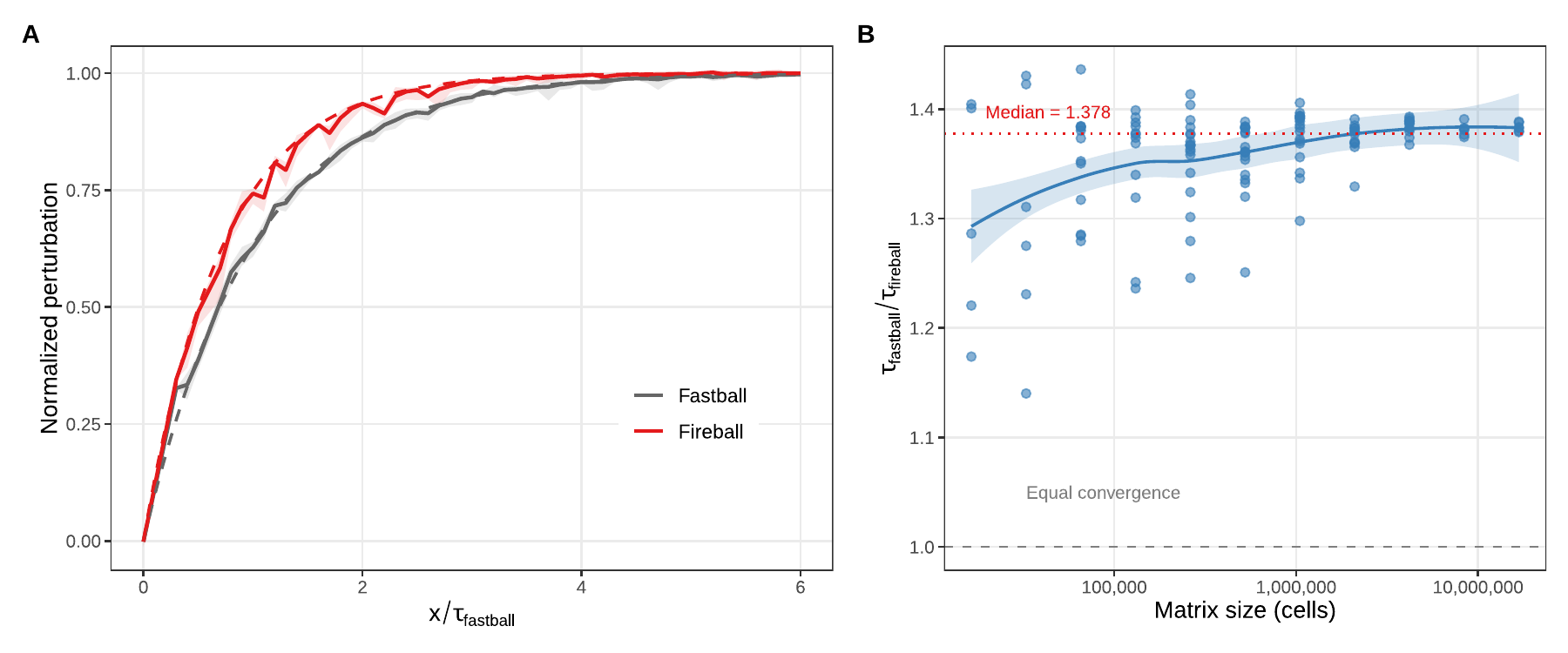}
\caption{Perturbation convergence of Fireball and Fastball across 126 benchmark matrices. (A) Mean normalized perturbation score as a function of pair-trades performed, with the x-axis normalized by $\tau_{\text{fastball}}$ (the characteristic relaxation time of Fastball). Solid lines show the mean across all matrix configurations; shaded areas indicate 95\% confidence intervals. Dashed lines show theoretical exponential relaxation curves ($1 - e^{-x/\tau}$ for each algorithm). Fireball reaches its mixing plateau at approximately 73\% of the trades required by Fastball, reflecting its faster per-trade mixing from simultaneous Global Curveball trades. (B) Convergence ratio ($\tau_{\text{fastball}} / \tau_{\text{fireball}}$) as a function of matrix size (log scale). Each point represents one benchmark configuration. The median ratio is 1.38 (red dotted line), consistent across all matrix sizes. The loess fit (blue line with 95\% CI) confirms no dependence on matrix size.
}
\label{fig:perturbation}
\end{figure*}

All the figures we have mentioned so far refer to Fastball--Fireball comparison for the same number of performed trades ($5 \times$ number of rows, i.e.\ the default used by R \emph{backbone::fastball}). However, the use of global curveball trades gives Fireball a faster mixing rate per trade compared to Fastball, which performs successive trades on independently sampled random pairs~\cite{Berger_Carstens2018, Carstens_etal2016}. This means that Fastball needs more trades than Fireball to achieve the same degree of mixing. We tested this empirically on our full set of benchmark matrices, finding that Fastball needs a median of $1.38\times$ more trades than Fireball to reach its mixing plateau, with the ratio being consistent across all matrix configurations and independent of matrix size, shape, and fill (Fig.~\ref{fig:perturbation}). If we compare execution times to reach comparable mixing---applying a correction factor of $1.38\times$ to the number of Fastball trades---the speedups achieved by Fireball are correspondingly larger (with a median of $3{,}147\times$ for GPU matrix generation; see Supplementary Table~S1).

The computational advances we demonstrated in this paper constitute a quantum leap in the field. We do not claim that our procedure cannot be further improved but, compared to the previously available approaches we have used here for comparison, we are convinced that, at least for the Curveball class of randomization approaches, we are now closer to the hardware limits, especially given that we moved the approach and implementation substantially closer to hardware-native operations. Still, our novel approach appears perfectly scalable with technological development.

The different bitpacking widths we already offer on the basis of available hardware are a good example: the CPU backend automatically exploits 256-bit or 512-bit SIMD instructions where available, achieving $4\times$ to $10\times$ additional speedup over the 64-bit baseline, with the same code ready to exploit wider instruction sets as they become available in future hardware generations. The same applies to the growing accessibility of high-performance GPUs. More parallel threads translate directly into faster execution; more VRAM allows larger batches of null matrices to be processed in a single pass, reducing kernel launch overhead and CPU--GPU data transfer costs; and more efficient interconnect technologies would further reduce the remaining transfer overheads. Beyond the x86 architecture targeted here, the algorithm is portable to other platforms: ARM processors supporting SVE/SVE2 already offer SIMD widths of up to 2048 bits, and wider SIMD on x86 (beyond the current 512-bit maximum) has been discussed as a future extension. In both cases, our bitpacking approach would directly benefit without algorithmic changes. Regardless of future developments, also thanks to the user-friendly, open source implementations we are providing with this paper, we are confident that our method will rapidly become a standard across multiple disciplines, paving the way for easy implementation of large-scale analyses and applications previously made impractical or impossible by computational demand.

\begin{table*}[t!]
\centering
\small
\caption{Speedup of Fireball over state-of-the-art tools. GPU kernel indicates random matrix generation only in GPU, without data transfer back to CPU; GPU end-to-end (Py/R) includes both random matrix generation and data transfer from GPU to CPU. For the CPU variants, we report here the fastest (8-core, AVX-512) and slowest (single-core, scalar) configurations; intermediate configurations are reported in Supplementary Information, Table S1. The comparison refers to Fireball and Fastball performing the same number of trades. In Supplementary Table S2 we report the comparison for comparable Markov Chain mixing in Fireball vs Fastball, achieved by setting the number of trades for Fastball to $1.38\times$ that of Fireball (see Methods for details).
}
\label{tab:speedup}
\begin{tabular}{llllrr@{\hspace{4pt}}r}
\toprule
Task & Implementation & Comparison & Median & Min & Max \\
\midrule
Matrix generation & GPU kernel (Py) & Fastball (R) & 2,867.1 & 1,012.2 & 8,665 \\
 & GPU end-to-end (Py) &  & 212.6 & 62.3 & 610.1 \\
 & CPU-8 AVX-512 (Py) &  & 111.8 & 63.2 & 386.9 \\
 & GPU end-to-end (R) &  & 28.8 & 3.4 & 108.4 \\
 & CPU-1 scalar (R) &  & 4.1 & 1.9 & 13.7 \\
\midrule
NODF null model & GPU (Py) & Fastball + vegan (R) & 79,733 & 6,268.7 & 224,290.2 \\
 & GPU (R) &  & 70,085.2 & 1,985.1 & 209,622.9 \\
 & CPU-8 AVX-512 (Py) &  & 7,275.5 & 2,358.5 & 25,050.7 \\
 & CPU-1 scalar (R) &  & 283.3 & 159.7 & 504.6 \\
\bottomrule
\end{tabular}
\end{table*}

\section*{Methods}

\subsection*{Bitpacked trade algorithm}

Bitpacked trades are fully equivalent to Fastball trades, which ensures Markov Chain convergence towards uniform sampling. We represent each matrix row as a sequence of 64-bit integers (``words''), where each bit corresponds to an element (i.e.\ a 0 or 1) in that row. A trade between a pair of bitpacked rows proceeds in four steps, each operating on whole words simultaneously (a detailed worked example is provided in Supplementary Information):

\emph{Step 1---Find exclusives}: Using bitwise AND and NOT, isolate columns where only one row has a 1:
\begin{align}
A_{\mathrm{only}}[w] &= A[w] \mathbin{\&} (\mathord{\sim} B[w]) \notag\\
B_{\mathrm{only}}[w] &= B[w] \mathbin{\&} (\mathord{\sim} A[w]) \notag
\end{align}
processing all columns in a single CPU instruction per word.

\emph{Step 2---Count}: A hardware popcount instruction counts the set bits in each exclusive mask in one cycle, giving the number of tradeable positions $T$ and the number $K$ that must be reassigned to row $A$ to preserve its row sum.

\emph{Step 3---Clear and collect}: Remove all tradeable bits from both rows and merge them into a single pool mask:
\begin{equation}
\mathrm{Tradeable}[w] = A_{\mathrm{only}}[w] \mathbin{|} B_{\mathrm{only}}[w] \notag
\end{equation}
The cleared rows retain only their shared presences.

\emph{Step 4---Randomly redistribute}: Assign exactly $K$ of the $T$ tradeable positions to row $A$ (and the remainder to row $B$) via a uniformly random selection, restoring both rows to their original row sums while preserving all column sums.

Although step~4 (randomly reassigning tradeable elements) might seem trivial, it poses a computational challenge and becomes a potential bottleneck in the bitpacked pipeline. In a straightforward implementation (as in Curveball or Fastball), we would walk through the tradeable bits one by one and assign presences using a Fisher-Yates randomization approach. That is, for each bit, we would assign it to $A$ with probability (slots remaining for $A$) / (positions remaining). This would guarantee that each row retains its original number of ones while generating a uniformly random redistribution of the tradeable positions. However, this purely sequential operation becomes time consuming for large matrices with many tradeable elements, and might reduce substantially the advantage from the first bitpacking steps (also requiring back and forth conversion from bitpacked to numeric representation). We therefore implemented a more efficient procedure which permits to operate directly on the bitpacked matrix representation, bypassing the sequential dependency by reformulating the redistribution as a non-parametric selection problem.

Instead of processing the tradeable positions in a serial queue, the algorithm treats all tradeable positions within the rows simultaneously. Let $T$ be the total number of tradeable positions isolated in the current row pair (computed efficiently via population count operations on the bitpacked masks), and let $K$ be the fixed number of ones that must be assigned to row $A$ to preserve its original row sum. To achieve a uniformly random redistribution without sequential coin flips, the algorithm assigns a uniform pseudo-random numeric weight to each active tradeable position. Mathematically, choosing a random subset of size $K$ out of $T$ elements is equivalent to assigning a random weight to each of the $T$ elements, then identifying the $K$-th smallest weight (the threshold or pivot), and finally assigning all elements whose weight is less than or equal to this threshold to row $A$, and the remaining elements to row $B$.

Sorting the weights to find the threshold would cost 
$O(T \log T)$. A partial Fisher-Yates selection (as for standard Curveball and Fastball implementations) avoids sorting and is $O(T)$, but is inherently sequential and requires unpacking. Here we adopted a different, more efficient approach. Rather than generating each position's full random weight at once and sorting all $T$ values to find the $K$-th smallest, we locate this threshold using a ``radix select'' procedure~\cite{Alabi_etal2012}, which identifies it without ever fully sorting or ranking the $T$ positions.

The procedure works as follows: (1) for each pass, enough 64-bit random words are generated to cover every position still under consideration---one bit per position---with each word supplying, in a single operation, independent random bits for 64 positions at once, rather than generating one weight per position sequentially; (2) at each pass, the positions still under consideration are divided into two groups based on this bit: a ``zero'' group and a ``one'' group, corresponding to the current bit of each position's partially-generated weight; (3) if the zero group is smaller than $K$ (the number of positions still needing to be assigned to row $A$), then every position in it necessarily has a weight below the threshold, so all of it is confirmed for row $A$, and the search for the remaining assignments continues only among the one group, with $K$ reduced accordingly; (4) if instead the zero group is at least as large as $K$, then the threshold must lie among its members, so the one group is confirmed for row $B$ and discarded from further consideration, and the search continues only among the zero group; (5) this bit generation and splitting is repeated---each pass consuming one new bit per position still under consideration---until the number of positions left under consideration exactly equals the number of assignments still needed for row $A$, at which point all remaining positions are assigned to row $A$ and the procedure terminates.

On the rare occasion that two or more positions still hold identical bit-sequences after this process (i.e., their generated weights have matched at every pass so far), additional bits are generated for those specific positions only, and the split-and-assign logic above is reapplied until the tie is resolved. Because each pass operates on all positions still under consideration simultaneously---generating the required number of 64-bit words and performing the zero/one split as a vectorized operation, rather than one position at a time---the procedure is well suited to parallel computation, which was the primary motivation for its use here. Each pass requires 5--6 operations, and passes are needed until there are no ties. Ties depend on row size. We capped passes at 256. After that, ties are deterministically resolved. In theory that might break uniformity of sampling, but the probability of that event occurring even in a very large matrix is infinitesimal.

The actual number of operations required remains lower than a Fisher-Yates approach would need, though this advantage narrows as matrix size and the number of tradeable positions per row grow. However, the reduction in operation count is, in fact, the minor benefit. The major advantage of this approach is that it completely avoids unpacking the binary matrix into boolean arrays at any point. The selection process operates directly on the packed 64-bit blocks and outputs a \emph{threshold mask}---a 64-bit bitmask in which each bit is set to 1 if the corresponding position's random weight fell below the threshold (destined for row $A$) and 0 otherwise (destined for row $B$). The final redistribution is then applied instantly across the entire length of the packed rows using elementary bitwise operators, with no intermediate unpacking step:
\begin{align}
A'[w] &= \bigl(A[w] \mathbin{\&} \overline{\mathrm{Trd}[w]}\bigr) \mathbin{|} \bigl(M[w] \mathbin{\&} \mathrm{Trd}[w]\bigr) \label{eq:newA}\\
B'[w] &= \bigl(B[w] \mathbin{\&} \overline{\mathrm{Trd}[w]}\bigr) \mathbin{|} \bigl(\overline{M[w]} \mathbin{\&} \mathrm{Trd}[w]\bigr) \label{eq:newB}
\end{align}
where $\mathrm{Trd}$ denotes the Tradeable mask, $M$ the threshold mask, and $\overline{X}$ denotes bitwise NOT. The term $\mathbin{\&}\;\overline{\mathrm{Trd}}$ preserves all non-tradeable bits of the original row unchanged, while $\mathbin{\&}\;\mathrm{Trd}$ (combined with $M$ or its complement) inserts the newly decided bits only into the positions that were actually redistributed. By leveraging parallel weight generation together with bit-level radix select, this implementation replaces a variable, data-dependent loop with a fixed-step data-filtering pipeline operating natively on packed words---drastically reducing not just the operation count, but the memory traffic and branching that unpacking would otherwise require. Like Fastball, Fireball avoids the sorting step required by the original Curveball algorithm. However, whereas Fastball achieves this through an unsorted adjacency-list representation, Fireball operates directly on fixed-position bitpacked rows. Bit position implicitly encodes column indices, so no sorting, merging, or index reconstruction is ever required.

\subsection*{Notes on 64-bit architecture}

The bitpacking strategy adapts to the available hardware width at each level of the compute hierarchy. In the GPU implementation, individual CUDA threads operate on 32-bit registers; a 64-bit AND+popcount is internally decomposed into two 32-bit operations. Nevertheless, 64-bit packing remains advantageous because it halves the number of loop iterations and memory transactions per row-pair compared to 32-bit packing, reducing loop overhead and instruction count. Each GPU thread has access to up to 255 registers (32-bit each), so the two registers required per 64-bit word impose no meaningful pressure on occupancy. The GPU's performance advantage derives not from wider arithmetic but from massive thread-level parallelism: thousands of row-pairs are evaluated concurrently across streaming multiprocessors, with high memory bandwidth (${\sim}900$~GB/s) hiding latency through warp-level scheduling. On the CPU, 64-bit operations map directly to native register width on all modern x86-64 processors, making 64-bit the natural baseline for bitpacked computation. However, SIMD (Single Instruction, Multiple Data) extensions allow processing wider vectors in a single instruction cycle. With AVX2, available on virtually all x86 processors since 2013, 256-bit registers process four 64-bit words simultaneously, yielding approximately $4\times$ speedup over scalar 64-bit code. On server-class hardware supporting AVX-512 with the VPOPCNTDQ extension, 512-bit registers process eight 64-bit words per cycle with native hardware popcount, achieving approximately $8$--$10\times$ speedup. The Fireball CPU backend automatically selects the widest available instruction set at compile time, falling back gracefully from 512-bit to 256-bit to 64-bit scalar code, ensuring optimal performance across hardware generations without user intervention.

\subsection*{GPU parallelization}
GPUs offer thousands of lightweight threads that can simultaneously  trade. We exploit this by parallelising across two dimensions: across matrices (one CUDA block per matrix) and across row pairs within each matrix (threads within a block). The execution proceeds in synchronous rounds. At each round, random row pairings are generated in parallel using a Feistel-network pseudorandom permutation~\cite{Luby_Rackoff1988, Black_Rogaway2002}: given $r$ rows, the Feistel cipher maps indices ${0, 1, \ldots, r-1}$ to a random permutation without any sequential dependencies, allowing each thread to compute its assigned pair independently in $O(1)$ time---unlike a Fisher-Yates shuffle, which requires $O(r)$ sequential steps. A single kernel launch assigns up to 256 threads per matrix, with each thread handling one or more row pairs via a stride loop---for $k = 1{,}000$ matrices of $1{,}000$ rows, this means 256,000 threads executing concurrently, collectively processing all 500,000 trades. Each thread performs the bitpacked trade for its assigned row pair: identifying exclusive columns via bitwise
AND and NOT operations across 64 columns per clock cycle, then redistributing them using an adaptive radix select procedure.
Because the Feistel permutation guarantees that no row appears in more than one pair, all trades within a round are fully   independent and require no synchronisation barriers. Our Feistel network uses eight rounds, which ensures that row pairings are
statistically indistinguishable from uniform random matchings~\cite{Luby_Rackoff1988}.
  
Once all threads within a block complete their assigned pairs, a lightweight barrier separates rounds---the entire procedure
executes within a single kernel launch, eliminating inter-round kernel launch overhead. After $m$ rounds (default 10,   corresponding to $5 \times \text{rows}$ pair-trades---the default used by the R Fastball implementation~\cite{Domagalski_etal2021}), all $k$ matrices have been independently randomized. The total GPU compute for 1,000 matrices of $4{,}096$ rows $\times 4{,}096$ columns and a fill of 0.48 with 10 global curveball trade rounds (i.e.\ 20,480
pair-trades per matrix) is approximately 38ms (and 2.3s for end-to-end generation with randomized matrices transferred to CPU).
The overhead of synchronising between rounds is negligible because all threads perform near-identical work (same number of 64-bit words to scan), resulting in minimal idle time at the barrier.

Input matrices are automatically transposed so that the longer dimension is treated as rows, maximizing the number of independent row pairs available for parallel GPU threads. In Python, the output array is transposed back to the original orientation via a NumPy view (a metadata-only operation with zero memory cost); in R, the column-major storage layout allows the transposition to be achieved implicitly by reinterpreting the memory buffer with swapped dimensions, requiring no data movement in either direction.

Executing all trades of a round simultaneously---rather than sequentially, as in Fastball---ensures a faster mixing of the MC chain, by ensuring that all rows participate in each round~\cite{Berger_Carstens2018, Carstens_etal2016}. To compare the mixing efficiency of Fastball and Fireball, we quantified how quickly each algorithm's perturbation from the original binary matrix approached its stationary value as a function of the number of edge-swap steps performed. For each algorithm and starting matrix, we generated randomized matrices at increasing numbers of trades (Fastball) or rounds (Fireball, converted to trade-equivalent units), and computed a perturbation score as the proportion of cells differing from the original matrix~\cite{Carstens_etal2018}. For each resulting trajectory, we fitted a self-starting asymptotic regression model (SSasymp, R stats package):
\begin{equation}
y(x) = A_\infty + (R_0 - A_\infty) \cdot e^{-e^{\mathrm{lrc}} \cdot x}
\label{eq:mixing}
\end{equation}
where $A_\infty$ is the estimated stationary (plateau) perturbation level, $R_0$ is the fitted perturbation at $x = 0$ (expected $\approx 0$, used as a sanity check), and the characteristic relaxation time was derived as $\tau = 1/\exp(\mathrm{lrc})$---the number of steps required to reach ${\sim}63\%$ of the plateau value (${\sim}99\%$ after approximately $5\tau$). The ratio of the two algorithms' $\tau$ estimates was used as a measure of relative mixing speed, and $5\tau$ was used to derive a conservative recommendation for the minimum number of steps required to approach near-uniform sampling.

\subsection*{Fused kernel design}

Rather than launching separate kernels for permutation generation and trade execution, both steps are combined into a single kernel that executes all rounds internally. Row pairings are generated on-the-fly via a Feistel pseudorandom permutation---each thread computes its own assigned pair in $O(1)$ using only the round seed and its thread index, with no shared-memory permutation array and no sequential generation step. This eliminates intermediate storage of pairings in global memory and reduces kernel launch overhead to a single launch for the entire randomization procedure, regardless of the number of rounds. Finally, matrix initialisation exploits device-to-device memory transfer. The original matrix template is uploaded to the GPU once via a Host-to-Device transfer, and then replicated into $N$ independent copies using Device-to-Device memcpy, which operates at approximately 900~GB/s compared to approximately 12~GB/s over PCIe. This eliminates the $N$ repeated Host-to-Device transfers that would otherwise be required, one per null matrix.

\subsection*{GPU-native null model testing}

The observation that data transfer dominates the pipeline leads to a deeper insight. In virtually all applications of null model analysis, randomized matrices are not an end in themselves---they are intermediate products consumed by a downstream metric to produce a test statistic. In a typical null model analysis, the end product is not the randomized matrices themselves but a test statistic (e.g., a $p$-value) obtained by comparing an observed metric against the distribution of the same metric computed on thousands of null matrices. The typical workflow generates 10,000 matrices, computes a metric (nestedness, modularity, C-score) on each, and derives a $p$-value. If both the generation and the metric computation execute on GPU, the matrices never leave GPU memory and the transfer bottleneck vanishes entirely.

The approach is particularly suited to metrics based on row and/or column occurrence overlap and segregation which includes a wide set of metrics commonly used in community ecology, social science and, in general, any scientific applications where quantifying overlap or segregation of interactions is relevant. As an example, we demonstrate this concept on the most popular metric for nestedness analysis, NODF (Nestedness based on Overlap and Decreasing Fill)~\cite{AlmeidaNeto_etal2008}, which constitutes a standard in community ecology. The metric is computed by first sorting rows and columns of a presence-absence matrix with $n$ rows and $m$ columns in descending order of their marginal totals. Then, for each pair of columns (or rows) $i$ and $j$ (where $i$ is more species-rich/connected than $j$), a paired nestedness score ($N_{\text{paired}}$) is calculated: $N_{\text{paired}} = 0$ if the marginal total of $i$ is less than or equal to $j$, and $N_{\text{paired}} = (\text{shared interactions} / \text{total interactions in } j) \times 100$ if the marginal total of $i$ is strictly greater than $j$. The global NODF index is computed as:
\begin{equation}
\mathrm{NODF} = \frac{\sum N_{\text{paired(col)}} + \sum N_{\text{paired(row)}}}{\frac{n(n-1)}{2} + \frac{m(m-1)}{2}}
\label{eq:nodf}
\end{equation}
The resulting index ranges from 0 (no nestedness) to 100 (perfectly nested matrix).

We implemented a CUDA kernel that computes NODF directly on the bitpacked representation. Each row of the binary matrix is packed into a sequence of 64-bit words, where each bit represents one column (1 = presence, 0 = absence). This encoding allows the overlap between two rows to be computed via bitwise AND followed by population count (popcount): the AND isolates columns where both rows have a presence, and popcount counts the resulting set bits. Each AND+popcount instruction pair evaluates 64 column co-occurrences in two clock cycles, replacing what would otherwise require 64 sequential comparisons and 64 additions. Row marginal sums (fill) are computed once as the sum of popcount over all words in a row. For the directional NODF metric, only pairs $(i, j)$ where $\mathrm{fill}_i > \mathrm{fill}_j$ contribute. For each such pair, the contribution is $\mathrm{overlap} / \mathrm{fill}_j$. The same logic is applied to column pairs after transposing and repacking the matrix column-wise. The final NODF score is the average contribution across all valid row-pairs and column-pairs, scaled to $[0, 100]$.

Since all pair evaluations are independent, they are distributed across thousands of GPU threads executing in parallel, rather than sequentially. The complete pipeline (generate $n$ null matrices + compute NODF on each) returns $n$ NODF values to the CPU. For $n=10{,}000$ the transfer is of tens of kilobytes instead of tens of gigabytes for moderately large matrices.

\subsection*{Open source packages}

We developed two user-friendly packages (in R and Python) that provide access to the CUDA kernels for both Fireball matrix generation and the directional null model metrics (NODF, C-score). Both packages also include a C/C++ CPU implementation of the bit-packed algorithms, with optional OpenMP multi-core parallelization. The packages offer two modes of operation: (i) generating a set of randomized matrices from a single input matrix, or (ii) performing GPU-only null model analysis, taking a single matrix as input and returning the null distribution and test statistics for the selected metric. As discussed below, the first mode incurs overheads from GPU$\to$CPU data transfer that dominate computing time, reducing the benefits of GPU parallelization---though still providing a substantial speedup compared to existing tools. The code requires an NVIDIA GPU with CUDA support for GPU acceleration, but runs in CPU-only mode on any x86\_64 system. All source code and documentation are available at \texttt{https://github.com/giovannistrona/fireball}.

\subsection*{Benchmarking}

We compared our GPU implementation against backbone::fastball (the current state-of-the-art R package). We also compared our GPU NODF implementation (combined with GPU Fireball) against the standard combination of backbone::fastball~\cite{Domagalski_etal2021} and vegan::nestednodf~\cite{Oksanen_etal2013}. We conducted tests on a large set of randomly generated matrices with row and column size varying in $\{128, 256, 512, 1024, 2048, 4096\}$ and fill varying in $\{0.015, 0.03, 0.06, 0.12, 0.24, 0.48\}$, for a total of 126 combinations (keeping row number $\geq$ col number). For a fair comparison, we performed 10 global-trade rounds in Fireball and an equivalent number of trades in Fastball (i.e.\ $5 \times \max(\text{rows}, \text{cols})$). We kept track of raw matrix randomization time (without the matrices leaving GPU) as well as end-to-end matrix-to-matrices generation in both Python and R environment. We replicated the tests also for the CPU Fireball implementation (and bitpacked NODF), both in one-core non parallel version, as a fair comparison to Fastball; and parallelized across a modest number of CPUs (8), which would correspond to a real world use case for consumers' hardware setups lacking GPU support.

\subsection*{NODF validation}

We computed Z score for NODF (based on 10,000 null matrices) on all bipartite networks from the Web of Life database (\texttt{https://www.web-of-life.es/})~\cite{Fortuna_etal2014} using both Fireball GPU NODF function and Fastball randomization combined with vegan::nestednodf function. To ensure comparable mixing between Fastball and Fireball, we transposed matrices where column number was larger than row number, and then we performed, for each null matrix, 10 rounds of global curveball trades for Fireball, and $1.38 \times 5 \times rows$ sequential trades for Fastball. We then compared the two series of Z score to demonstrate statistical equivalence of the two approaches. The dataset includes 318 matrices of varying size, from a few cells to ${\sim}0.5$M cells.

\subsection*{Use of AI tools}
  
The development of Fireball was assisted by an agentic AI system (Claude, Anthropic, accessed via Kiro CLI) operating directly in the development environment with     
access to the filesystem, terminal, and build tools. The AI contributed to code implementation and optimization, debugging, benchmark scripting and execution, and     
manuscript preparation (including LaTeX formatting, figure generation, and verification of reported numbers against benchmark outputs). All algorithmic and
architectural decisions---including the bitpacked representation, radix select procedure, Feistel-based row pairing, fused kernel design, and GPU parallelization      
strategy---were conceived by the authors. All outputs were reviewed and validated by the authors through testing on empirical data and comparison against established  
tools.

\subsection*{Data Availability}

All source code and documentation are available at \texttt{https://github.com/giovannistrona/fireball}. Both R and Python packages provide access to CUDA kernels for Fireball matrix generation and GPU-native null model metrics (NODF, C-score), as well as C/C++ CPU implementations with optional OpenMP parallelization.

\subsection*{Author Contributions}

G.S.\ conceived and designed the study, developed the algorithms, implemented the code, and wrote the manuscript. G.V.C.\ contributed to implementation and testing.

\subsection*{Competing Interests}

The authors declare no competing interests.

\bigskip

\bibliographystyle{apalike}
\bibliography{references}

\clearpage
\setcounter{figure}{0}
\setcounter{table}{0}
\renewcommand{\thefigure}{S\arabic{figure}}
\renewcommand{\thetable}{S\arabic{table}}

\begin{figure}[h!]
\centering
\textbf{\Large Supplementary Information}\\[12pt]
\includegraphics[width=\textwidth]{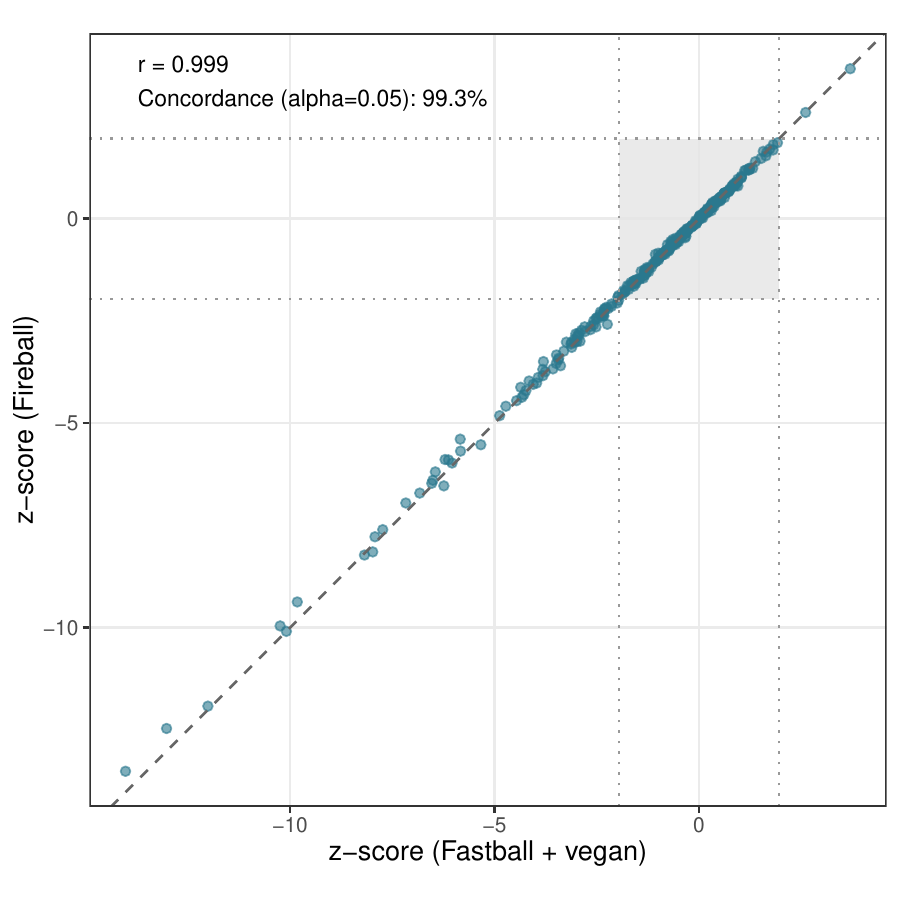}
\caption{ Agreement between Fireball and Fastball + vegan NODF z-scores across 304 empirical ecological networks from the Web of Life database. Each point represents one network. The grey shaded region indicates the non-significant zone ($|z| \leq 1.96$). Dashed diagonal line indicates perfect agreement; dotted lines mark significance thresholds. Both methods used 10,000 null matrices per network, with matrices transposed to a common orientation (rows $\geq$ columns) and Fastball trades scaled by $1.38\times$ to ensure comparable mixing (see Methods). The two methods produced statistically indistinguishable results ($R^2 = 0.999$), with 99.3\% concordance in significance calls at $\alpha = 0.05$ (2 discordant networks out of 304). In both cases, the difference between Fastball and Fireball z-scores was negligible ($-0.09$ and $-0.07$), with the discordance arising from z-values sitting at the edge of the significance threshold (Fastball: $-1.961$, $-1.984$; Fireball: $-1.876$, $-1.914$).
}
\end{figure}
\FloatBarrier

\begin{figure}[h!]
\centering
\includegraphics[width=\textwidth]{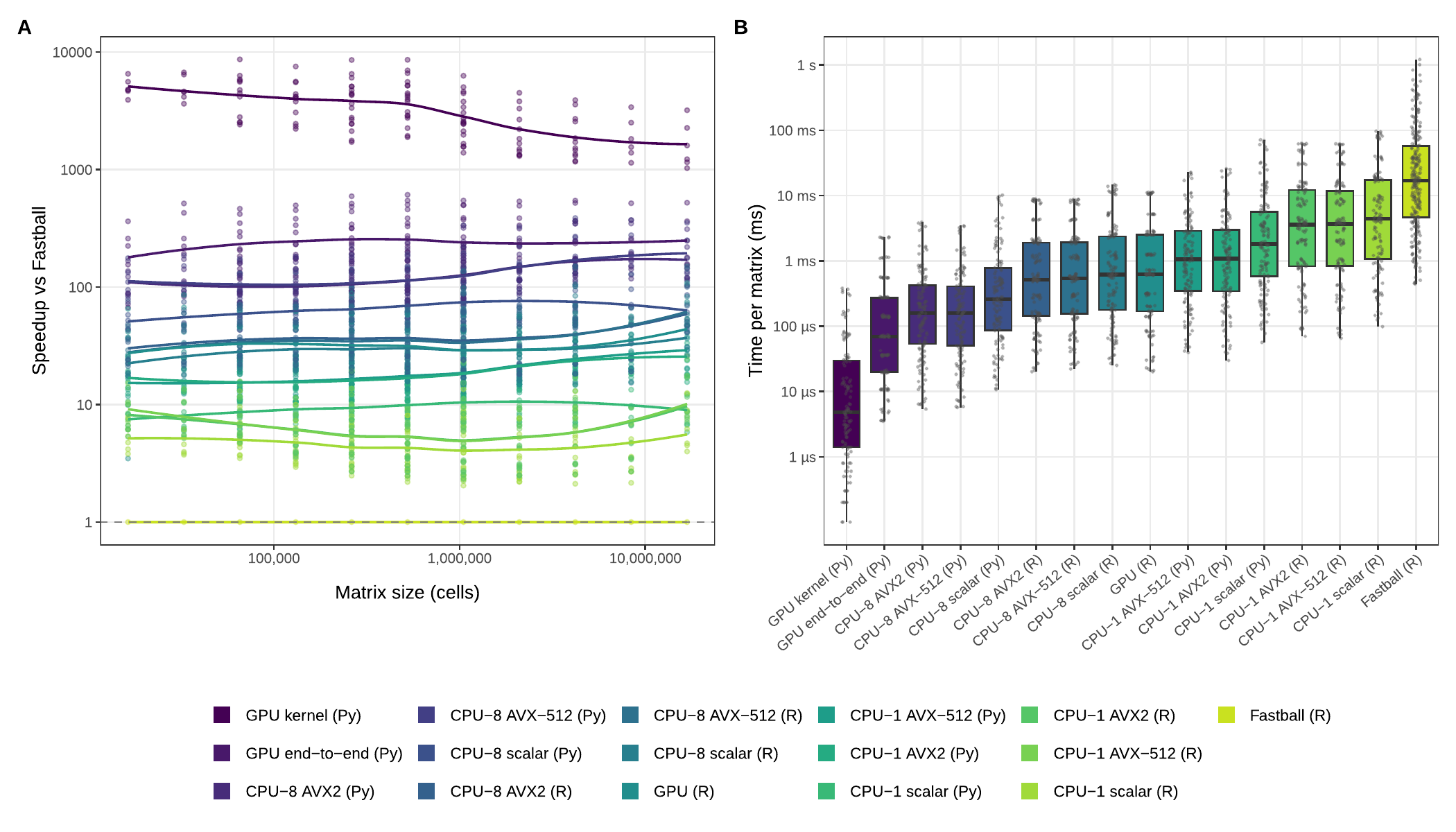}
\caption{Performance benchmarks of Fireball vs.\ Fastball across 126 matrix configurations varying in size, shape and fill. The figure shows raw GPU speedup, end-to-end speedup including GPU$\to$CPU data transfer in Python and R, and CPU-only bitpacked implementations (scalar, AVX2, AVX-512; single- and multi-threaded) compared to Fastball. The comparison refers to comparable Markov Chain mixing in Fireball vs Fastball, achieved by setting the number of trades for Fastball to $1.38\times$ that of Fireball (see Methods for details).}
\end{figure}
\FloatBarrier

\begin{figure}[h!]
\centering
\includegraphics[width=\textwidth]{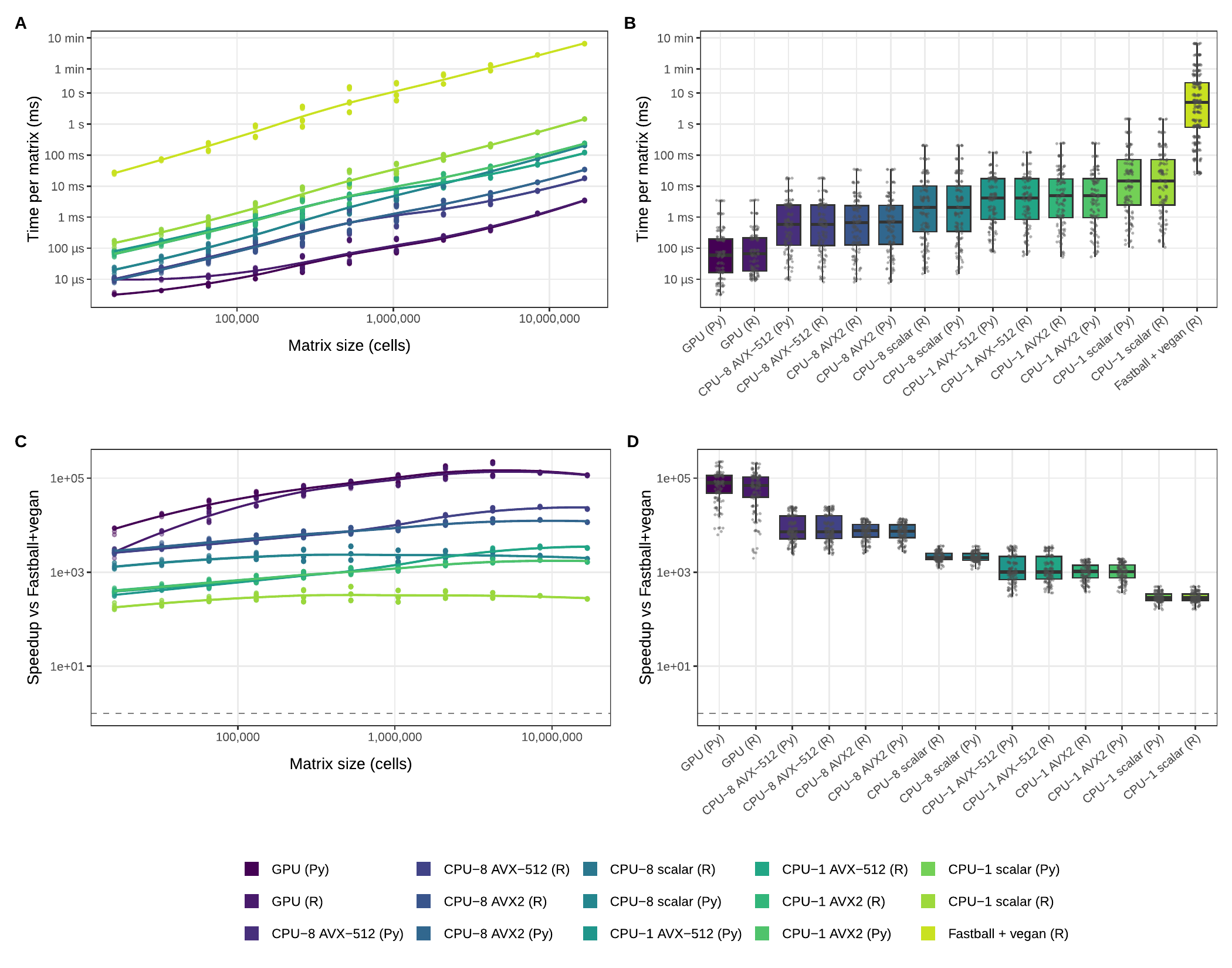}
\caption{Combined Fireball + GPU NODF benchmarks. Speedup of Fireball GPU NODF vs.\ Fastball + vegan::nestednodf as a function of matrix size. CPU bitpacked NODF speedups under different parallelization and SIMD configurations. GPU implementations achieve speedups of up to 5 orders of magnitude (${\sim}250{,}000\times$), driven primarily by GPU-side NODF computation with no data transfer overhead. The comparison refers to comparable Markov Chain mixing in Fireball vs Fastball, achieved by setting the number of trades for Fastball to $1.38\times$ that of Fireball (see Methods for details).}
\end{figure}
\FloatBarrier

\begin{table*}[h!]
\centering
\small
\caption{Full speedup comparison across all implementations and SIMD widths. GPU kernel indicates random matrix generation only in GPU, without data transfer back to CPU; GPU end-to-end (Py/R) includes both random matrix generation and data transfer from GPU to CPU. We report all CPU variants (1 and 8 cores; scalar, AVX2 and AVX-512 corresponding to 64, 256 and 512 bit bitpacking). The comparison refers to Fireball and Fastball performing the same number of trades.
}
\label{tab:speedup_full}
\begin{tabular}{llllrr@{\hspace{4pt}}r}
\toprule
Task & Implementation & Comparison & Median & Min & Max \\
\midrule
Matrix generation & GPU kernel (Py) & Fastball (R) & 2,867.1 & 1,012.2 & 8,665 \\
 & GPU end-to-end (Py) &  & 212.6 & 62.3 & 610.1 \\
 & CPU-8 AVX-512 (Py) &  & 111.8 & 63.2 & 386.9 \\
 & CPU-8 AVX2 (Py) &  & 108.6 & 59.1 & 347.6 \\
 & CPU-8 scalar (Py) &  & 56.0 & 38.1 & 153.2 \\
 & CPU-8 AVX2 (R) &  & 32.6 & 16.2 & 144.6 \\
 & CPU-8 AVX-512 (R) &  & 31.2 & 14.4 & 150.5 \\
 & GPU (R) &  & 28.8 & 3.4 & 108.4 \\
 & CPU-8 scalar (R) &  & 25.8 & 14.0 & 87.6 \\
 & CPU-1 AVX-512 (Py) &  & 16.0 & 9.2 & 53.6 \\
 & CPU-1 AVX2 (Py) &  & 15.9 & 9.2 & 49.4 \\
 & CPU-1 scalar (Py) &  & 8.1 & 5.4 & 21.3 \\
 & CPU-1 AVX2 (R) &  & 5.5 & 2.2 & 24.1 \\
 & CPU-1 AVX-512 (R) &  & 5.5 & 2.1 & 25.8 \\
 & CPU-1 scalar (R) &  & 4.1 & 1.9 & 13.7 \\
\midrule
NODF null model & GPU (Py) & Fastball + vegan (R) & 79,733 & 6,268.7 & 224,290.2 \\
 & GPU (R) &  & 70,085.2 & 1,985.1 & 209,622.9 \\
 & CPU-8 AVX2 (R) &  & 7,579.3 & 2,505.6 & 13,796.9 \\
 & CPU-8 AVX2 (Py) &  & 7,455.3 & 2,646.9 & 13,692.7 \\
 & CPU-8 AVX-512 (R) &  & 7,316 & 2,382.2 & 25,581.6 \\
 & CPU-8 AVX-512 (Py) &  & 7,275.5 & 2,358.5 & 25,050.7 \\
 & CPU-8 scalar (R) &  & 2,042.9 & 1,191.1 & 3,661.5 \\
 & CPU-8 scalar (Py) &  & 2,031 & 1,152.7 & 3,619.2 \\
 & CPU-1 AVX2 (R) &  & 1,038.3 & 376.1 & 1,902.4 \\
 & CPU-1 AVX2 (Py) &  & 1,035.4 & 355.6 & 1,934.9 \\
 & CPU-1 AVX-512 (R) &  & 1,014 & 361.9 & 3,621 \\
 & CPU-1 AVX-512 (Py) &  & 1,012.9 & 306.5 & 3,641.1 \\
 & CPU-1 scalar (Py) &  & 283.9 & 159.2 & 504.3 \\
 & CPU-1 scalar (R) &  & 283.3 & 159.7 & 504.6 \\
\bottomrule
\end{tabular}
\end{table*}
\FloatBarrier

\begin{table*}[h!]
\centering
\small
\caption{Full speedup comparison across all implementations and SIMD widths. GPU kernel indicates random matrix generation only in GPU, without data transfer back to CPU; GPU end-to-end (Py/R) includes both random matrix generation and data transfer from GPU to CPU. We report all CPU variants (1 and 8 cores; scalar, AVX2 and AVX-512 corresponding to 64, 256 and 512 bit bitpacking). The comparison refers to comparable Markov Chain mixing, achieved by setting the number of trades for Fastball to $1.38\times$ that of Fireball (see Methods for details).}
\label{tab:speedup_mixing_full}
\begin{tabular}{llllrr@{\hspace{4pt}}r}
\toprule
Task & Implementation & Comparison & Median & Min & Max \\
\midrule
Matrix generation & GPU kernel (Py) & Fastball (R) & 3,146.8 & 1,029.1 & 8,665 \\
 & GPU end-to-end (Py) &  & 223.5 & 67.0 & 610.1 \\
 & CPU-8 AVX2 (Py) &  & 117.5 & 64.7 & 347.6 \\
 & CPU-8 AVX-512 (Py) &  & 115.1 & 69.0 & 386.9 \\
 & CPU-8 scalar (Py) &  & 59.8 & 41.0 & 153.2 \\
 & CPU-8 AVX2 (R) &  & 34.0 & 17.1 & 144.6 \\
 & CPU-8 AVX-512 (R) &  & 33.0 & 15.2 & 150.5 \\
 & GPU (R) &  & 30.1 & 3.5 & 108.4 \\
 & CPU-8 scalar (R) &  & 26.5 & 14.8 & 87.6 \\
 & CPU-1 AVX-512 (Py) &  & 17.9 & 9.9 & 53.6 \\
 & CPU-1 AVX2 (Py) &  & 17.1 & 10.4 & 49.4 \\
 & CPU-1 scalar (Py) &  & 8.6 & 5.8 & 21.3 \\
 & CPU-1 AVX-512 (R) &  & 6.2 & 2.2 & 25.8 \\
 & CPU-1 AVX2 (R) &  & 6.1 & 2.3 & 24.1 \\
 & CPU-1 scalar (R) &  & 4.4 & 2.0 & 13.7 \\
\midrule
NODF null model & GPU (Py) & Fastball + vegan (R) & 79,745.4 & 6,268.7 & 224,290.2 \\
 & GPU (R) &  & 70,091.2 & 1,985.1 & 209,622.9 \\
 & CPU-8 AVX2 (R) &  & 7,585.3 & 2,505.6 & 13,796.9 \\
 & CPU-8 AVX2 (Py) &  & 7,457.6 & 2,646.9 & 13,692.7 \\
 & CPU-8 AVX-512 (R) &  & 7,303 & 2,382.2 & 25,581.6 \\
 & CPU-8 AVX-512 (Py) &  & 7,273.1 & 2,358.5 & 25,050.7 \\
 & CPU-8 scalar (R) &  & 2,062.3 & 1,191.1 & 3,661.5 \\
 & CPU-8 scalar (Py) &  & 2,041.5 & 1,152.7 & 3,619.2 \\
 & CPU-1 AVX2 (R) &  & 1,038.3 & 376.1 & 1,902.4 \\
 & CPU-1 AVX2 (Py) &  & 1,035.3 & 355.6 & 1,934.9 \\
 & CPU-1 AVX-512 (R) &  & 1,013.7 & 361.9 & 3,621 \\
 & CPU-1 AVX-512 (Py) &  & 1,012.9 & 306.5 & 3,641.1 \\
 & CPU-1 scalar (Py) &  & 285.8 & 159.2 & 504.3 \\
 & CPU-1 scalar (R) &  & 284.7 & 159.7 & 504.6 \\
\bottomrule
\end{tabular}
\end{table*}
\FloatBarrier

\end{document}